\documentclass[preprint,review,11pt,a4paper,nonatbib]{elsarticle}
\usepackage[margin=1in]{geometry}

\usepackage{amsthm,amsmath,amssymb}

\usepackage{booktabs}
\usepackage{siunitx}
\usepackage{array}

\usepackage{setspace}

\usepackage[english]{babel}
\usepackage{csquotes}
\makeatletter
\let\c@author\relax

\makeatother
\usepackage[backend=biber,style=apa,natbib=true]{biblatex}
\DeclareLanguageMapping{english}{english-apa}
\AtBeginBibliography{\setlength{\emergencystretch}{2em}}
\usepackage{graphicx}
\usepackage{adjustbox} 
\graphicspath{{Figure/}}
\usepackage{float}
\usepackage{placeins}
\usepackage{needspace}
\usepackage{subcaption}

\usepackage{tcolorbox}
\usepackage{tikz}
\usetikzlibrary{matrix}

\usepackage[shortlabels]{enumitem}
\usepackage{xr-hyper}
\usepackage[colorlinks=true,allcolors=blue]{hyperref}
\makeatletter

\newcommand{\Rmnum}[1]{\expandafter\@slowromancap\romannumeral #1@}

\makeatother

\theoremstyle{plain}
\newtheorem{theorem}{Theorem}

\newtheorem{proposition}{Proposition}
\newtheorem{corollary}{Corollary}
\theoremstyle{definition}

\newtheorem{remark}{Remark}

\newcommand{\Chat}{\widehat C}
\newcommand{\AAc}{\widehat A}
\newcommand{\hc}{h_C}
\newcommand{\hh}{h_{\widehat C}}
\newcommand{\HH}{\mathcal H}
\newcommand{\R}{\mathbb R}
\newcommand{\norm}[1]{\left\lVert#1\right\rVert}
\newcommand{\Cov}{\operatorname{Cov}}
\newcommand{\Var}{\operatorname{Var}}
\newcommand{\tr}{\operatorname{tr}}
\newcommand{\diag}{\operatorname{diag}}
\journal{European Journal of Operational Research}

\IfFileExists{supplement.aux}{\externaldocument{supplement}}{%
\newlabel{app:data}{{B}{S10}{Yield Data and Maturity Coverage}{appendix.appendix.B}{supplement.pdf}}
\newlabel{app:inference}{{D.3}{S15}{Paired Bootstrap Inference}{subsection.appendix.D.3}{supplement.pdf}}
\newlabel{app:instrument-grid}{{F.5}{S24}{Instrument-Space Design and Dependence Sensitivity}{subsection.appendix.F.5}{supplement.pdf}}
\newlabel{app:japan}{{D.2}{S14}{Tail Losses on the Japanese Ladder Portfolio}{subsection.appendix.D.2}{supplement.pdf}}
\newlabel{app:models}{{C}{S12}{Model Specifications and Estimation Diagnostics}{appendix.appendix.C}{supplement.pdf}}
\newlabel{app:optional-estimators}{{G.11}{S37}{Exploratory Adaptive Covariance Estimation}{subsection.appendix.G.11}{supplement.pdf}}
\newlabel{app:oracle-score-sensitivity}{{F.4}{S23}{Population and Trade-Time Decision Scores}{subsection.appendix.F.4}{supplement.pdf}}
\newlabel{app:revision-checks}{{G}{S26}{Extended Empirical and Numerical Analyses}{appendix.appendix.G}{supplement.pdf}}
\newlabel{sec:hedge_sets}{{S2.7}{S5}{Hedge Instrument Availability}{subsection.supplement.2.7}{supplement.pdf}}
\newlabel{sec:ladder}{{S2.6}{S4}{Tail Losses on the Japanese Ladder}{subsection.supplement.2.6}{supplement.pdf}}
\newlabel{tab:cross}{{S2.2}{S3}{Changes in projected reconstruction RMSE under joint fitting}{table.caption.3}{supplement.pdf}}
\newlabel{tab:frontier}{{S3.3}{S8}{Change in population hedge variance from retaining three instrument directions}{table.caption.8}{supplement.pdf}}
\newlabel{tab:lookback}{{F.3}{S22}{Validation history and trading costs on a common sample}{table.caption.34}{supplement.pdf}}
\newlabel{tab:output-refit}{{S2.1}{S2}{Reconstruction errors and joint-fit risk levels}{table.caption.2}{supplement.pdf}}
\newlabel{tab:refit-a}{{D.5}{S16}{Refitted AE versus PCA}{table.caption.21}{supplement.pdf}}
\newlabel{tab:refit-w}{{D.6}{S16}{Refitted R-AE versus refitted AE}{table.caption.22}{supplement.pdf}}
\newlabel{tab:rev-attribution}{{G.3}{S28}{Symmetric decomposition for refitted networks, test mean squares}{table.caption.40}{supplement.pdf}}
\newlabel{tab:rev-bootstrap}{{G.15}{S35}{Number of intervals excluding zero and Holm-adjusted rejections}{table.caption.52}{supplement.pdf}}
\newlabel{tab:rev-calendar}{{G.1}{S26}{Historical estimation timing and publication intervals in the evaluation period}{table.caption.38}{supplement.pdf}}
\newlabel{tab:rev-joint-boot}{{G.16}{S35}{Joint-fit sensitivity: number of confidence intervals excluding zero and Holm rejections}{table.caption.53}{supplement.pdf}}
\newlabel{tab:rev-rank}{{G.5}{S29}{Historical score rank correlations by outcome}{table.caption.42}{supplement.pdf}}
\newlabel{tab:rev-score}{{G.4}{S28}{Historical decision-score medians and binding shares}{table.caption.41}{supplement.pdf}}
\newlabel{tab:rev-selection-account}{{G.7}{S30}{Selection accounting across nine cells}{table.caption.44}{supplement.pdf}}
\newlabel{tab:validation-cells}{{F.2}{S21}{Paired risk differences for selection by constrained regret}{table.caption.33}{supplement.pdf}}
}
\begin{document}
\begin{frontmatter}
\title{Which Covariance Errors Matter for Interest Rate Hedging? Evidence from Yield Curve Reconstruction}
\author[ttu]{Yifan He\corref{cor1}}
\ead{yifan.he@ttu.edu}
\author[ttu]{Svetlozar T. Rachev}
\ead{zari.rachev@ttu.edu}
\affiliation[ttu]{organization={Department of Mathematics and Statistics, Texas Tech University},
  city={Lubbock}, state={Texas}, postcode={79409}, country={USA}}
\cortext[cor1]{Corresponding author.}

\begin{abstract}
Which covariance estimation errors change a constrained bond hedge? The relevant discrepancy is the change in instrument covariances with the portfolio remaining after a reference hedge. We characterize exact invariance under convex constraints, bound the position response in the candidate risk metric, and give a candidate-side regret certificate with exact slack. Under training orthogonality, these errors depend on reconstruction residuals alone; reconstruction-only hedges cannot reduce their own projected training residual risk relative to the reference position. Monthly hedges for three portfolios in the United States, Germany and Japan (1994--2023) show that exposure weighting improves reconstruction in all nine unhedged portfolios but only one at model-specific positions after output refitting. Selection by past constrained losses rather than curve reconstruction lowers volatility in seven of nine cells; none survives multiplicity adjustment, and the exercise is exploratory. When direct covariance estimates are included, loss-based selection improves on the fixed sample covariance in only three cells and increases turnover. Controlled experiments show when instrument dimension, estimation history and existing regularization make compression valuable.
\end{abstract}

\end{frontmatter}

\section{Introduction}\label{sec:intro}
A manager hedging a seven-year asset with two-, five- and ten-year instruments may place greater weight on the seven-year yield when fitting a curve model. Yet a model that reconstructs that yield perfectly can still produce an excessive hedge if it understates the variance of an instrument. The relevant question is which errors change the decision, not merely which model best reconstructs the curve.

This question arises at the intersection of covariance estimation, constrained quadratic optimization and decision-focused model selection. Earlier work relates yield-curve modeling errors to portfolio exposures \citep{carcano2009yield,carcano2011alternative}, and factor estimation precision to hedge instability \citep{quaedvlieg2022hedging}. Factor covariance estimates can improve minimum-variance asset allocation \citep{conlon2025asset}; errors in covariance inputs also change portfolio choice \citep{chopra1993errors,michaud1989}. Our setting has a fixed target and a restricted set of traded instruments. Unlike a budget-constrained global minimum-variance portfolio, covariance rescaling need not preserve the optimizer when a common positive penalty is fixed \citep{fonseca2026geometry}.

The first contribution is to express the change in hedge optimality in terms of the covariance between the available instruments and the portfolio remaining after a reference hedge. Classical variational-inequality and quadratic-program sensitivity principles \citep{daniel1973,dafermos1988,qiu1992sensitivity,boyd2004convex} give exact decision equivalence, a curvature-adjusted position bound and a candidate-side regret certificate. The contribution lies in applying these classical arguments to distinguish curve reconstruction, instrument-specific errors, and consequences for a constrained hedge. When training fitted values are orthogonal to residuals, the projected covariance discrepancy is exactly a signed covariance between residual instrument returns and residual reference portfolio returns. This also exposes a systematic own-position reconstruction effect.

The second contribution compares common-position and model-specific reconstruction accuracy in a monthly historical experiment. Principal component analysis (PCA) and autoencoders (AE) are evaluated with and without exposure weighting, and with direct sample and shrinkage covariance benchmarks. Conditional least-squares output refitting separates the representation from numerical error in fitting the final layer. The third contribution is a diagnostic of model selection: past constrained hedge loss can improve on selection by curve reconstruction when only representations are allowed, but its apparent advantage largely disappears against a fixed sample-covariance hedge. Oracle comparisons in simulations distinguish diagnostic quality from predictive performance. A controlled instrument regression shows how the benefit of compression depends on the number of slopes, amount of data and existing regularization.

A practical workflow uses pre-decision covariance estimates, common constraints, projected errors and candidate-side certificates relative to a direct benchmark, common- and own-position residuals, and realized risk and turnover on completed validation intervals. A large position change or certificate does not establish future risk reduction; prospective evidence after costs is needed before recommending a selection policy.

\section{Related Literature}\label{sec:literature}
Interest-rate hedging based on yield-curve factors distinguishes the dimension of a curve from the dimension of the trades \citep{litterman1991common,carcano1997hedging,carcano2009yield}. Classical factor methods use linear projections; nonlinear autoencoders generalize the representation \citep{baldi1989neural,kramer1991nonlinear,hinton2006reducing,kratsios2021neu}. The distinction between latent dimension and the covariance rank of decoded values is important: nonlinear decoding can retain more than three covariance directions even with a three-dimensional bottleneck. Residual covariance corrections are related to factor covariance estimation, which often regularizes or models residual dependence \citep{fan2008high,fan2013large}. In our setting a complete residual correction exactly recovers the training sample covariance when fitted values and residuals are orthogonal. Diagonal corrections need not do so.

Direct covariance regularization also improves some portfolio decisions \citep{ledoit2004well,mantilla2022regularization}. Decision-oriented evaluation is different from reconstruction or global covariance loss; see \citet{shi2025improving,kim2025estimating}. In the global minimum-variance setting, \citet{fonseca2026geometry} identifies decision-invariant symmetric perturbations and scale invariance. With a fixed target, common ridge and position constraints, the relevant matrix action and boundary conditions differ. Sensitivity of positive-definite optimization problems is classical \citep{daniel1973,dafermos1988,qiu1992sensitivity}; our regret certificate is a particular quadratic completion. We also distinguish estimation sensitivity from optimization-induced selection bias \citep{smith2006}.

Decision-focused learning uses a downstream optimization problem in model fitting \citep{amos2017optnet,elmachtoub2022smart,mandi2024decision,wilder2019melding}. \citet{cont2026generative} use generative models to construct market scenarios for hedging. Here the fitted representations are trained using reconstruction losses, not directly on the hedge objective. The decision-focused comparison occurs through model assessment and rolling selection using completed months. This isolates the question of whether reconstruction-focused training is a reliable guide to constrained decision quality.

\section{Model, Estimation and Hedge Design}\label{sec:methods}
\subsection{Exposures and Risk}\label{sec:hedge-optimization}
Let $\tau\in\R^d$ be a vector of maturities in years and $y_{t,j}$ the continuously compounded zero-coupon yield in decimal units. The shock $x_{t+1,j}=10^4(y_{t+1,j}-y_{t,j})$ is in yield basis points (bp). For a fixed-maturity normalized zero-coupon position the exact pure-rate shock return is
\begin{equation*}
R_j(x)=10^4\{\exp(-\tau_j x_j/10^4)-1\}.
\end{equation*}
Let $a$ be target market-value weights, $s=-\tau\odot a$, $J$ the $m$ traded maturity indices, and $H$ the $d\times m$ matrix with columns $-\tau_j e_j$, $j\in J$. The hedge weights $h$ and target weights are fractions of initial target value. Write $v(h)=s+Hh$. Linearized profit and loss (P\&L) is $v(h)^\top x$; the historical evaluation uses exact pure-rate repricing
\[
\pi(a,h;x)=a^\top R(x)+h^\top R_J(x).
\]
All P\&L is in portfolio-value bp ($10^{-4}$ of initial value). These are shocks to estimated fixed-maturity zero-coupon curves, not traded bond returns. Carry, roll-down, rolling maturities, funding and market impact are excluded; even cost-adjusted shock P\&L is not an implementable strategy's total return.

We study three targets of initial duration seven years: a 7-year bullet, a 4/10-year equally weighted barbell, and a ladder with equal market value at each of years 4--10. The base hedge instruments are 2-, 5- and 10-year zero coupons. For each covariance input $C_0\succeq0$, the common quadratic program is
\begin{equation}
\label{eq:qp}
 h_{C_0}=\arg\min_{h\in\HH} J_{C_0}(h),\qquad
 J_{C_0}(h)=v(h)^\top C_0v(h)+h^\top Ph,
\end{equation}
where $\HH=[-2,2]^m$ and $P=\rho\diag(\tau_J^2)$, with $\rho$ equal to $10^{-4}$ times the mean diagonal entry of the raw training covariance. All models use the same limits and positive penalty in the same window. The positive ridge makes the solution unique, including when limits bind. The full sample-covariance hedge is equivalently a penalized, bound-constrained regression on the traded instruments; ten curve nodes do not require estimating ten regression slopes.

We evaluate the standard deviation of exact P\&L and historical expected shortfall (ES) at 97.5\% of the loss $-\pi$, averaging the worst 2.5\% of empirical mass with fractional boundary weight. These measures are in portfolio-value bp. Reconstruction root mean squared error (RMSE) is in yield bp, or in portfolio-value bp after exposure projection; reconstruction is measured after the shock is observed, with positions determined beforehand. Turnover is the sum of absolute changes in normalized hedge weights, including the first trade from zero, annualized to 252 intervals.

\subsection{Representations and Covariance Estimators}\label{sec:representation}
Center the $n$ training shocks on their sample mean $\bar x$ and scale by the common root mean square
\[
z_i=(x_i-\bar x)/\sigma,\qquad
\sigma^2=(nd)^{-1}\sum_i\norm{x_i-\bar x}_2^2.
\]
An encoder and decoder give $\widehat z_i=g_\phi(f_\theta(z_i))$. The training criterion is
\begin{equation}
\label{eq:weights}
L=\frac{\sum_i(z_i-\widehat z_i)^\top W(z_i-\widehat z_i)}{n\tr(W)},\qquad
 W=I+\frac{\lambda}{3}\sum_{k=1}^3u_ku_k^\top,\quad u_k=s_k/\norm{s_k}_2,\quad \lambda=3.
\end{equation}
For ordinary PCA and AE set $W=I$; for exposure-weighted PCA (W-PCA) and AE (R-AE) use the displayed fixed exposure matrix, with $\lambda=3$. The portfolio directions are fixed across the additional hedge-set comparisons. Normalization ensures no portfolio dominates solely by its exposure magnitude. Weighted PCA applies ordinary rank-three PCA to the row-oriented training matrix postmultiplied by the Cholesky factor $L_W$ of $W=L_WL_W^\top$, then maps fitted rows back by $L_W^{-1}$.

Both nonlinear networks use a $10$--$12$--$3$--$12$--$10$ architecture, with hyperbolic tangent in the 12-unit layers and affine bottleneck and output layers. Parameters are unbounded; the objective has no additional penalty. We use L-BFGS-B \citep{byrd1995limited,virtanen2020scipy}, Glorot uniform initialization \citep{glorot2010understanding} with a fixed seed, 2,400 iterations at most, relative function reduction tolerance $10^{-6}$ and projected-gradient tolerance $10^{-5}$. A success flag can reflect either criterion. The inverse transform is $\widehat x_i=\bar x+\sigma\widehat z_i$. We compare the joint optimization output with an affine output refit that fixes the preceding hidden features and solves multivariate least squares with an intercept by singular value decomposition on training observations only.

For $\epsilon=x-\widehat x$, center each series on its own training mean and use divisor $n-1$. Define
\begin{align*}
C&=\Cov(x),\quad K=\Cov(\widehat x,\epsilon),\quad C_{\rm rec}=\Cov(\widehat x),\\
 C_{\rm diag}&=C_{\rm rec}+\diag(\Cov(\epsilon)),\qquad
 C_{\rm res}=C_{\rm rec}+\Cov(\epsilon).
\end{align*}
All three candidate matrices are positive semidefinite. Exactly,
\[
 C-C_{\rm rec}=\Cov(\epsilon)+K+K^\top,\qquad C-C_{\rm res}=K+K^\top.
\]
PCA has $K=0$ because retained and omitted scores are uncorrelated, and W-PCA has this property in transformed coordinates and hence after inverse transformation. For AE, fix final hidden features $v_i$ and write $\widehat z_i=Bv_i+b$, $e_i=z_i-\widehat z_i$. Differentiation of \eqref{eq:weights} gives
\[
\nabla_B L=-\frac{2W}{n\tr(W)}\sum_i e_iv_i^\top,\qquad
\nabla_b L=-\frac{2W}{n\tr(W)}\sum_i e_i .
\]
Because $W$ is positive definite, at a conditional optimum both sums vanish. Then $\Cov(e,v)=0$, $\Cov(e,\widehat z)=0$ and $K=0$ up to numerical accuracy. The common weight matrix cancels from the normal equations; rank deficiency may affect coefficients but not fitted training values. This does not require optimal training of the entire network. The map learned in the nonlinear layers may still depend on $W$. No out-of-sample orthogonality is implied.

The direct benchmarks are Full ($C$) and Ledoit--Wolf shrinkage (Shrink) \citep{ledoit2004well,pedregosa2011scikit}, $(1-\alpha)S_n+\alpha \tr(S_n)I/d$ where $S_n$ uses divisor $n$ and the intensity is estimated on the training sample. The direct sample uses divisor $n-1$; Table~\ref{tab:rev-selection-account} compares matched covariance scales. Other benchmarks include unhedged, dollar value of a basis point (DV01), and key-rate-duration (KRD) hedges, linear networks and rank-truncated decoded covariances (Appendix~\ref{app:models}).

\subsection{Computational Implementation and Verification}\label{sec:computational-verification}
Claude (Anthropic) assisted preliminary mathematical derivations, Lean~4 formalizations, and reference implementation and simulation checks. ChatGPT (OpenAI) assisted mathematical rederivation, formal audit, code development, and empirical and simulation computations. Selected finite-dimensional identities and inequalities were machine checked using Lean~4.37.1 and Mathlib~v4.37.1; general closed-convex-set existence, kernel dimension, spectral conditions and strict active-face margins are supported by conventional proofs. The computational verification comprises 17 modules, 186 theorem axiom audits and numerical checks on 750 synthetic covariance pairs (Appendix~\ref{app:revision-checks}). Numerical checks are not mathematical proofs, and empirical conclusions are not formalized. The numerical results derive from the original observations and specified simulation procedures, not language-model-generated numerical observations.

\section{Decision-Equivalent Covariance Errors}\label{sec:theory}
\subsection{Projected Response and Invariance}\label{sec:position-error}
Let $C$ be a reference covariance and $\Chat$ a candidate, with the same $P$, $H$ and feasible set. Put
\[
 A_C=H^\top CH+P,\quad \AAc=H^\top\Chat H+P,\quad
 r_C(h)=H^\top C(s+Hh)+Ph,\quad \nabla J_C(h)=2r_C(h).
\]
Use $r_{\Chat}$ analogously, $v_C=s+H\hc$, $\Delta h=\hh-\hc$, and define
\begin{equation*}
g=H^\top(\Chat-C)v_C .
\end{equation*}
This is the change in instrument covariances with the \emph{same} reference portfolio after it has been hedged: target--instrument and instrument--instrument errors can offset each other. Let $N_{\HH}(h)=\{z:z^\top(y-h)\le0\ \forall y\in\HH\}$ be the outward normal cone. Write $\norm{u}_A^2=u^\top Au$ for positive definite $A$.

\begin{theorem}[Decision equivalence and metric response]
\label{thm:main}
Let $C,\Chat$ be symmetric positive semidefinite, $P$ symmetric positive definite, and $\HH\subset\R^m$ nonempty, closed and convex. Both minimizers exist and are unique. Then:
\begin{enumerate}
\item\label{itm:decision-equivalence} $\hh=\hc$ if and only if $-(r_C(\hc)+g)\in N_{\HH}(\hc)$.
\item\label{itm:metric-projection} $\hh$ is the $\AAc$-metric projection of $\hc-\AAc^{-1}(r_C(\hc)+g)$ onto $\HH$.
\item\label{itm:metric-bound} $\norm{\Delta h}_{\AAc}^2+r_C(\hc)^\top\Delta h\le -g^\top\Delta h$, with $r_C(\hc)^\top\Delta h\ge0$. In particular,
\begin{equation*}
\norm{\Delta h}_{\AAc}\le\norm{g}_{\AAc^{-1}},\qquad
\norm{\Delta h}_2\le\norm{g}_2/\lambda_{\min}(\AAc).
\end{equation*}
\item\label{itm:interior-response} If both half-gradients vanish at their own solutions, then
\begin{equation*}
\Delta h=-\AAc^{-1}g .
\end{equation*}
\end{enumerate}
\end{theorem}
\begin{proof}
Positive definiteness makes both objectives coercive and strictly convex, hence existence follows from closedness and nonemptiness and uniqueness from strict convexity. The optimality conditions are $r_C(\hc)^\top(y-\hc)\ge0$ and $r_{\Chat}(\hh)^\top(y-\hh)\ge0$ for every $y\in\HH$. Since $r_{\Chat}(\hc)=r_C(\hc)+g$, the candidate condition at $\hc$ gives \hyperref[itm:decision-equivalence]{(\ref*{itm:decision-equivalence})}. Complete the square in $J_{\Chat}$ about $\hc$ for \hyperref[itm:metric-projection]{(\ref*{itm:metric-projection})}. Evaluate the reference inequality at $\hh$ and the candidate inequality at $\hc$; use $r_{\Chat}(\hh)=r_C(\hc)+g+\AAc\Delta h$. This proves the first inequality in \hyperref[itm:metric-bound]{(\ref*{itm:metric-bound})}. Cauchy--Schwarz in the $\AAc$ metric yields the first bound, and Euclidean Cauchy--Schwarz and the spectral lower bound give the second. The zero-displacement case is immediate. When both half-gradients vanish, the affine identity gives \hyperref[itm:interior-response]{(\ref*{itm:interior-response})}.
\end{proof}

\begin{corollary}[Box and common-face conditions]\label{cor:box}
For $\HH=\prod_j[\ell_j,u_j]$, exact equivalence holds precisely when the perturbed half-gradient at $\hc$ vanishes on free coordinates, is nonnegative at lower bounds and nonpositive at upper bounds. Singleton coordinates impose no sign restrictions. If both solutions share a free set $F$ and the same binding limits, then $\Delta h_j=0$ outside $F$ and $\Delta h_F=-\AAc_{FF}^{-1}g_F$. Conversely, this displacement gives the candidate solution if feasible and if its perturbed gradients satisfy the binding signs.
\end{corollary}
\begin{proof}
The variational inequality permits both directions at free coordinates and only the feasible direction at each bound. On a common face, restrict the affine half-gradient identity to $F$. These conditions are sufficient by the same variational inequality and uniqueness; when $F$ is empty, the displacement is zero.
\end{proof}

\begin{remark}[Stability of the active face]\label{rem:face-stability}
A sufficient strict-margin condition for retaining the active face is as follows. Let $F$ be reference free coordinates, $B$ nonsingleton binding coordinates, $\sigma_F$ the minimum free distance to a finite bound (infinite if none), $\mu_F=\lambda_{\min}(\AAc_{FF})$, $\rho_B=\min_{j\in B}|r_{C,j}(\hc)|>0$, and $a_B=\max_{j\in B}\norm{\AAc_{jF}}_2$. If
\[
\norm{g_F}_2<\mu_F\sigma_F,\qquad
\norm{g_B}_\infty+a_B\norm{g_F}_2/\mu_F<\rho_B,
\]
the common-face formula is feasible with preserved strict signs. The first inequality is omitted if $F$ is empty and the second then uses only $\norm{g_B}_\infty$; omit the second when $B$ is empty. \end{remark}
\begin{proof}
The free displacement is bounded by $\norm{g_F}_2/\mu_F$, and the binding gradient changes by $g_B+\AAc_{BF}\Delta h_F$. These are sufficient, not necessary, conditions.
\end{proof}

\begin{corollary}[Decision geometry and scale]\label{cor:geometry}
If $H$ has full column rank $m$ and $v_C\ne0$, the linear map $E\mapsto H^\top Ev_C$ from symmetric $d\times d$ matrices onto $\R^m$ has kernel dimension $d(d+1)/2-m$. At an interior reference hedge, admissible covariance errors in that kernel and only those errors preserve the position. For $\Chat=cC$, $c>0$, $c\ne1$, at an interior reference solution $g=-(c-1)P\hc$, hence invariance holds exactly when $\hc=0$.
\end{corollary}
\begin{proof}
For any desired $b\in\R^m$, set $z=H(H^\top H)^{-1}b$ and
\[
 E=\frac{zv_C^\top+v_Cz^\top}{v_C^\top v_C}
 -\frac{(v_C^\top z)v_Cv_C^\top}{(v_C^\top v_C)^2}.
\]
Then $Ev_C=z$, giving surjectivity and rank-nullity. At an interior reference, $r_C(\hc)=0$ and the normal cone is zero. For rescaling, use $H^\top Cv_C=-P\hc$. The kernel is in the ambient symmetric space; $C+E$ must still be positive semidefinite.
\end{proof}
In the historical application, $d=10$, $m=3$ and each target has an untraded exposure, so this kernel has dimension 52 of 55. A large global covariance error can be irrelevant; a small projected error may act along weakly identified directions. For interior pairs with eigenpairs $(\lambda_j,u_j)$ of $\AAc$, $\norm{\Delta h}_2^2=\sum_j(u_j^\top g)^2/\lambda_j^2$. At binding limits, $g=0$ remains sufficient but is no longer necessary.

\begin{remark}[Scale of a covariance input]\label{rem:scale}
Changing covariance scale alone is equivalent to changing the penalty: $J_{cC,P}=cJ_{C,P/c}$. For $c\ge1$, $\norm{h_{cC}-h_C}_P\le(c-1)\norm{h_C}_P$ even if active limits change.
\end{remark}
\begin{proof}
Set $\delta=h_{cC}-h_C$; adding the two optimality inequalities yields $\delta^\top(H^\top CH+P/c)\delta\le(1-1/c)h_C^\top P\delta$. The claim follows from positive semidefiniteness and Cauchy--Schwarz. \end{proof}
The divisor matching between estimates uses $c=n/(n-1)$.

\subsection{Residual Covariance and Regret}\label{sec:residual-theory}
For $C$ equal to the training covariance and $\Chat=C_{\rm rec}$, orthogonality $K=0$ gives $g=-H^\top\Cov(\epsilon)v_C$. Thus for interior pairs,
\begin{equation*}
\Delta h=\AAc^{-1}H^\top\Cov(\epsilon)v_C
=\AAc^{-1}\Cov(H^\top\epsilon,v_C^\top\epsilon).
\end{equation*}
At joint stopping points the cross terms $K+K^\top$ enter as well; under constraints the same substitution in the metric bound holds. A small residual variance for the target alone need not reduce its covariance with the instrument residuals. For any fixed position,
\[
 E[(v(h)^\top\epsilon)^2]\le\norm{v(h)}_2^2 E[\norm{\epsilon}_2^2].
\]
The bound depends on the position and cannot rank models which use different positions.

Define reference regret $R_C=J_C(\hh)-J_C(\hc)$. In a box, writing $B_C$ for its binding indices at the reference, direct expansion gives
\begin{equation}
\label{eq:regret}
 R_C=\norm{\Delta h}_{A_C}^2+2\sum_{j\in B_C}|r_{C,j}(\hc)||\Delta h_j|.
\end{equation}
The second term can cause first-order loss upon release of a binding limit; at an interior pair the regret is $g^\top\AAc^{-1}A_C\AAc^{-1}g$. Define $e=H^\top(\Chat-C)(s+H\hh)$.
\begin{proposition}[Candidate-side regret certificate]
\label{prop:cert}
Under Theorem~\ref{thm:main},
\begin{equation*}
0\le\norm{\Delta h}_{A_C}^2\le R_C\le-2e^\top\Delta h-\norm{\Delta h}_{A_C}^2\le e^\top A_C^{-1}e.
\end{equation*}
The last bound requires the candidate position and the reference covariance, but not the reference optimal position. Its exact slack is
\[
e^\top A_C^{-1}e-R_C
=\norm{\Delta h+A_C^{-1}e}_{A_C}^2-2r_{\Chat}(\hh)^\top\Delta h\ge0.
\]
It is exact for an interior pair.
\end{proposition}
\begin{proof}
Expand the reference objective at $\hc$ for the lower bound. Expansion at $\hh$ gives\[R_C=2r_C(\hh)^\top\Delta h-\norm{\Delta h}_{A_C}^2.\] Substitute $r_C(\hh)=r_{\Chat}(\hh)-e$, then use candidate optimality, $r_{\Chat}(\hh)^\top\Delta h\le0$. Completing the square yields the bound and slack; when both half-gradients vanish, $A_C\Delta h=-e$ and the slack is zero.
\end{proof}
For a common face $F$, $g_F^\top\AAc_{FF}^{-1}g_F=\norm{\Delta h}_{\AAc}^2$ and the reduced certificate $e_F^\top A_{C,FF}^{-1}e_F=R_C$. This follows from the free-coordinate formula and the affine reference half-gradient, with zero displacement outside $F$. The full certificate can be loose when a limit changes.

\begin{proposition}[Own-position projected reconstruction]
\label{prop:own}
Let $D(h)=J_C(h)-J_{\Chat}(h)$. Under Theorem~\ref{thm:main},
\begin{equation*}
D(\hh)-D(\hc)=R_C+J_{\Chat}(\hc)-J_{\Chat}(\hh)
 \ge\norm{\Delta h}_{A_C}^2+\norm{\Delta h}_{\AAc}^2.
\end{equation*}
In particular $D(\hh)-D(\hc)\ge R_C\ge0$. If $C$ is the training covariance, $\Chat=C_{\rm rec}$ and $K=0$, then $D(h)=\Var(v(h)^\top\epsilon)$ and $g=-\nabla D(\hc)/2$. With zero training residual mean, the corresponding sample mean square is $(n-1)D(h)/n$.
\end{proposition}
\begin{proof}
Subtract the two definitions of $D$ and insert each model's own minimizer. Both regret differences are nonnegative. Expanding each quadratic at its minimizer gives its curvature term and a nonnegative first-order term by the variational inequality. The common penalty cancels in $D$, and the residual decomposition and differentiation give the remaining identities.
\end{proof}
The result compares one representation at two positions, not different representations at their own optima. It is a training-objective identity, not a prediction of subsequent losses. A reference covariance can be the sample estimate or, in experiments, the population covariance. A large departure from the former is not necessarily a large departure from the latter. For realized exact P\&L, $\delta\pi=\Delta h^\top R_J(x)$, so
\begin{equation}\label{eq:realized}
\Var(\pi_{\Chat})-\Var(\pi_C)=\Var(\delta\pi)+2\Cov(\pi_C,\delta\pi).
\end{equation}
A large change in realized P\&L can therefore improve or worsen risk.

\subsection{A Counterexample}\label{sec:example}
Consider centered shocks with $C=\left(\begin{smallmatrix}2&1\\1&1\end{smallmatrix}\right)$, $s=(1,0)^\top$, $H=(0,1)^\top$, $P=0.1$ and limits $[-2,2]$. Two rank-one maps using optimal affine outputs are $\widehat x_A=(x_1,x_1/2)^\top$ and $\widehat x_B=(x_2,x_2)^\top$. Both have orthogonal residuals; A has smaller expected squared error ($1/2$ versus 1), reconstructs the target perfectly and preserves the target--instrument covariance. Yet it understates instrument variance ($1/2$ instead of 1). Its hedge is $-5/3$ versus $-10/11$ for B, which equals Full. True hedged variances are $13/9$ and $122/121$. For A, $g=5/11$ and $\Delta h=-25/33$; penalized reference regret is $125/198$, exactly the certificate $(5/6)^2/(11/10)$. Its projected residual variance increases from $50/121$ at Full's hedge to $25/18$ at its own. The reconstruction ranking is reversed for hedge risk without a rank difference or suboptimal output fitting.

\section{Data and Retrospective Evaluation}\label{sec:data}
\subsection{Sample and Timing}\label{sec:sample-timing}
We use the Discount Bond Database's daily kernel-ridge zero-coupon yields downloaded November 23, 2026 \citep{discountbonddatabase,filipovic2026currencies,filipovic2026stripping}. The input runs from January 1990 through March 2023; Germany and Japan end at March 2023, which sets the common endpoint. The ten annual nodes are 12 through 120 months, in local currency; negative yields are retained. Shocks are computed between adjacent original publication dates when both endpoints contain all ten nodes. Missing dates are not filled and intervals with discarded endpoints are dropped. Strict maturity support requires every node to lie within the observed bond maturity range at both endpoints. It is used to assess extrapolation-sensitive movements; the base sample is broader.

\begin{table}[htbp]
\centering\singlespacing\caption{Daily input and evaluation samples}
\label{tab:sample}
\begin{adjustbox}{max width=\linewidth}
\begin{tabular}{lrrrrrr}
\toprule
Market & Levels & Changes & Strict input & Evaluation & Strict eval. & Input gaps $>3$\\\midrule
US & 8,311 & 8,310 & 8,310 & 7,309 & 7,309 & 264\\
Germany & 8,461 & 8,453 & 7,217 & 7,483 & 7,217 & 77\\
Japan & 8,137 & 8,131 & 5,681 & 7,161 & 5,681 & 278\\\bottomrule
\end{tabular}
\end{adjustbox}
\par\smallskip\small Input: January 1990--March 2023; evaluation: January 1994--March 2023. Strict counts require support at both endpoints. The last column counts usable input changes whose endpoints are more than three calendar days apart; Table~\ref{tab:rev-calendar} reports gaps during the evaluation period.
\end{table}
The first three components explain 99.25\%, 99.03\%, and 99.59\% of full-input sample variance in the US, Germany, and Japan respectively (Appendix~\ref{app:data}); these are descriptive, not rolling estimates. There are 351 monthly decisions per market. At the opening of the first eligible interval of the month, the last 756 changes ending by that opening are used for estimation and the positions are held over that month's evaluation intervals. Comparisons within a market use common dates. Across markets, adjacent training windows overlap on average 97.18--97.30\% (minimum 96.96\%). The future-perturbation audit (Appendix~\ref{app:revision-checks}) leaves past inputs, positions and selection choices invariant with a fixed array memory layout. The archive is retrospective; real-time availability of historical curve vintages is unverified.

\subsection{Selection and Inference}\label{sec:rolling}
For each month $t$, we average validation scores over completed months $t-12$ through $t-1$, computed at the historical representations and positions fitted using information available at the beginning of each month. At month $t$ the chosen model's newly estimated hedge is used. Thus month $t$ first contributes to selection in $t+1$. The evaluation comprises 339 decisions per cell, January 1995--March 2023.

For completed month $u$, let $V_u$ be the observed shock covariance and $h_{V_u}$ its hindsight optimizer with the original training penalty and limits. We compare curve reconstruction mean squared error (MSE), target-projected reconstruction MSE, squared covariance errors $F^2=\norm{\Chat_u-V_u}_F^2$ and $G^2=\norm{H^\top(\Chat_u-V_u)(s+Hh_{V_u})}_2^2$, regret $J_{V_u}(h_{\Chat_u})-J_{V_u}(h_{V_u})$, and realized exact repriced P\&L variance. Monthly scores have equal weight. Regret ranks candidates by realized linearized variance plus the original penalty, since the hindsight minimum is common across candidates. A short validation covariance may itself be noisy.

The four representations are PCA, W-PCA, output-refitted AE and output-refitted R-AE. The six-estimator set adds Full and Shrink; reconstruction scores are excluded from this set, as direct covariance estimators have no competing reconstruction. Ties follow the listed order. Selection was designed after observing historical fits and there is no verified untouched sample. All selection claims are exploratory.

For individual estimators we use 49,999 paired circular block-bootstrap draws of 20 observations at zero cost \citep{politis1992circular}; common dates are used within each market, conditioning on fitted models and positions. Holm adjustment \citep{holm1979simple} is applied separately to baseline (126), residual (144), and output-refit (126) contrast families. Sensitivity uses block lengths 10, 20, 40 and 60, with unchanged families. Selection uses 9,999 circular paths of twelve-month blocks, common calendar months across markets, and a separate 54-comparison Holm family: regret versus curve RMSE among representations, and six-candidate regret versus each fixed direct estimator, for both risk measures and all nine cells. Other selection comparisons are descriptive. Appendix~\ref{app:inference} defines the centered tests and gives cell-level intervals; Tables~\ref{tab:rev-bootstrap} and~\ref{tab:rev-joint-boot} give block-length sensitivities. These conditional intervals do not account for protocol searches or re-estimation of models inside resamples.

\section{Historical Evidence}\label{sec:empirical}
\subsection{Output Fitting, Reconstruction and Hedge Risk}\label{sec:mainresults}
Table~\ref{tab:refit} summarizes the nine-cell comparisons. PCA has the lowest ordinary reconstruction RMSE in each market, yet ordinary output-refitted AE has lower volatility and ES than PCA in seven cells apiece. Under joint fitting the counts are one and two. Among direct, duration and representation benchmarks, Full has lowest volatility in eight cells and lowest ES in seven. Comparing refitted AE to PCA, three volatility reductions and one ES reduction survive Holm adjustment, but neither refitted network has a significant improvement over Full. In the German barbell, AE lowers volatility by 0.109 bp versus PCA while raising it by 0.102 bp versus Full (both significant after adjustment). The assessed benefit therefore depends on the choice of benchmark.

\begin{table}[htbp]
\centering\singlespacing\caption{Refitted-network risk comparisons over nine cells}
\label{tab:refit}
\small
\begin{adjustbox}{max width=\linewidth}
\begin{tabular}{lrrrrrr}
\toprule
&\multicolumn{3}{c}{Volatility}&\multicolumn{3}{c}{97.5\% ES}\\
\cmidrule(lr){2-4}\cmidrule(lr){5-7}
Contrast&Median&Lower&Sig. $\downarrow/\uparrow$&Median&Lower&Sig. $\downarrow/\uparrow$\\\midrule
R-AE -- AE&0.103&1&0/0&0.342&1&0/0\\
AE -- PCA&-0.026&7&3/0&-0.046&7&1/0\\
R-AE -- W-PCA&0.017&3&1/0&0.059&3&1/0\\
AE -- Full&0.037&1&0/2&0.113&1&0/2\\
R-AE -- Full&0.134&0&0/4&0.444&1&0/1\\
AE -- joint AE&-0.119&9&4/0&-0.335&9&1/0\\
R-AE -- joint R-AE&-0.173&9&6/0&-0.540&9&2/0\\\bottomrule
\end{tabular}
\end{adjustbox}
\par\smallskip\footnotesize Medians in portfolio-value bp, first minus second model. Lower counts negative differences. Significant decreases/increases count Holm-adjusted $p<0.05$ in the 126-test refit family. Networks use affine output refits unless marked joint. Cell-level inference is in Tables~\ref{tab:refit-a} and~\ref{tab:refit-w}.
\end{table}

\begin{table}[htbp]
\centering\singlespacing\caption{Historical risk levels with output-refitted network covariances}
\label{tab:levels}
\small
\begin{adjustbox}{max width=\linewidth}
\begin{tabular}{llrrrrrr}
\toprule
&&\multicolumn{3}{c}{Volatility}&\multicolumn{3}{c}{97.5\% ES}\\
\cmidrule(lr){3-5}\cmidrule(lr){6-8}
Market&Target&AE&R-AE&Full&AE&R-AE&Full\\\midrule
US&Bullet&4.774&5.062&4.682&14.190&15.304&13.944\\
&Barbell&1.233&1.410&1.199&3.716&4.057&3.603\\
&Ladder&1.909&2.012&1.878&5.750&6.099&5.655\\
Germany&Bullet&3.375&3.383&3.338&12.111&12.127&12.103\\
&Barbell&0.816&0.814&0.713&2.807&2.788&2.422\\
&Ladder&1.453&1.459&1.454&5.169&5.178&5.229\\
Japan&Bullet&5.217&5.730&5.148&16.050&16.850&15.544\\
&Barbell&0.519&0.543&0.509&1.572&1.645&1.539\\
&Ladder&2.311&2.670&2.251&7.013&7.683&6.793\\\bottomrule
\end{tabular}
\end{adjustbox}
\par\smallskip\footnotesize Portfolio-value bp. All strategies use common dates, bounds, penalty and exact shock repricing. Full uses the raw sample covariance; networks use reconstruction-only covariance with the training-only affine output refit. Joint-fit risk and reconstruction errors are in Table~\ref{tab:output-refit}.
\end{table}
Table~\ref{tab:levels} presents risk levels for the refitted networks and Full. For the Japanese bullet and ladder, the point-estimate ES gaps for R-AE versus Full are 1.306 and 0.890 bp, respectively. Section~\ref{sec:ladder} decomposes the ES gaps into position and tail-reranking effects. In the full-curve reconstruction comparison, ordinary PCA RMSE is 0.507, 0.318 and 0.265 yield bp in the US, Germany and Japan, compared with refitted ordinary AE 0.848, 0.471 and 0.878 and refitted R-AE 0.828, 0.518 and 0.662 (Table~\ref{tab:output-refit}).

The output refit changes the reconstruction-only covariance by a median 0.67\% (AE) and 1.04\% (R-AE) in relative Frobenius norm, but the median position changes are 0.068 and 0.108. Volatility and ES decline in every cell; four and six volatility reductions survive adjustment, and one and two ES reductions, respectively. This separates sensitivity to numerical output fitting from effects of learned hidden features.

Adding complete residual covariance to the refitted networks recovers Full at every training window to numerical precision. Table~\ref{tab:orthog} documents this distinction. All 2,106 joint fits stop on function reduction with at least one output derivative above its gradient tolerance; the cross term accounts for the difference from Full under complete residual addition. The maximum refitted zero-cost volatility and ES discrepancies from Full are $7.15\times10^{-14}$ and $1.51\times10^{-13}$ portfolio-value bp. Diagonal residual addition is a different estimator, as it omits cross-maturity residual covariance. Under joint fitting it lowers volatility in nine cells for AE and seven for R-AE; only one ES reduction per network survives adjustment. These are comparisons with the respective reconstruction-only estimator. Full recovery is an in-sample covariance identity, not evidence of population optimality.

\begin{table}[htbp]
\centering\singlespacing\caption{Training orthogonality and recovery of Full}
\label{tab:orthog}
\small
\begin{adjustbox}{max width=\linewidth}
\begin{tabular}{lrrrr}
\toprule
&\multicolumn{2}{c}{Joint fit, median}&\multicolumn{2}{c}{Refit, maximum}\\
\cmidrule(lr){2-3}\cmidrule(lr){4-5}
Diagnostic & AE & R-AE & AE & R-AE\\\midrule
$\norm{\nabla_B L}_F$ & $1.84\times10^{-3}$ & $2.65\times10^{-3}$ & $6.85\times10^{-15}$ & $1.78\times10^{-14}$\\
$\norm{\nabla_b L}_2$ & $1.28\times10^{-3}$ & $1.77\times10^{-3}$ & $2.03\times10^{-14}$ & $2.31\times10^{-14}$\\
$\norm{K}_F$ & $6.37\times10^{-1}$ & $1.03$ & $5.88\times10^{-12}$ & $4.40\times10^{-12}$\\
$\norm{C_{\rm res}-C}_F$ & $9.56\times10^{-1}$ & $1.49$ & $1.17\times10^{-11}$ & $7.54\times10^{-12}$\\
$\norm{C_{\rm res}-C}_F/\norm{C}_F$ & $6.44\times10^{-3}$ & $9.91\times10^{-3}$ & $1.64\times10^{-14}$ & $2.00\times10^{-14}$\\
$\norm{h_{C_{\rm res}}-h_C}_2$ & $3.62\times10^{-2}$ & $3.44\times10^{-2}$ & $3.35\times10^{-12}$ & $2.97\times10^{-12}$\\\bottomrule
\end{tabular}
\end{adjustbox}
\par\smallskip\footnotesize $K=\Cov(\widehat x,\epsilon)$ in squared yield bp; position distances over 3,159 decisions per network, remaining rows over 1,053 windows. 
\end{table}

\subsection{Common versus Own Hedge Positions}\label{sec:common-main}
For residual map $i$ and position path $j$, define
\[
 E_{i,j}=\left\{\frac1T\sum_{t=1}^T[(s+Hh_{j,t-1})^\top\epsilon_{i,t}]^2\right\}^{1/2}.
\]
At a common position $E_{R,j}-E_{A,j}$ isolates the change in reconstruction. At own positions,
\[
 E_{R,R}-E_{A,A}=(E_{R,A}-E_{A,A})+(E_{R,R}-E_{R,A}).
\]
This decomposition is order dependent; the symmetric MSE attribution using both orderings is given in Table~\ref{tab:rev-attribution}. At a common hedge, both residuals project onto identical exposures, which need not be the exposures emphasized by training. The own-position inequality of Proposition~\ref{prop:own} holds in all 3,159 decisions for each of the four representations. For each representation, pooled test MSE at its own position is greater than at Full in all nine cells; the latter is a descriptive out-of-sample finding, not implied by the proposition.

\begin{table}[htbp]
\centering\singlespacing\caption{Exposure weighting: R-AE minus AE projected RMSE, refitted outputs}
\label{tab:common}
\small
\begin{adjustbox}{max width=\linewidth}
\begin{tabular}{llrrrrr}
\toprule
Market&Target&Unhedged&Full&AE&R-AE&Own\\\midrule
US&Bullet&-1.097&-0.205&-0.207&0.044&0.182\\
&Barbell&-1.224&-0.033&-0.040&0.059&0.143\\
&Ladder&-1.376&-0.060&-0.061&0.018&0.071\\
Germany&Bullet&-0.119&0.048&0.025&0.072&0.042\\
&Barbell&-0.422&-0.003&-0.007&0.004&-0.007\\
&Ladder&-0.385&0.015&0.008&0.025&0.016\\
Japan&Bullet&-1.643&0.247&0.205&0.544&0.732\\
&Barbell&-0.133&0.009&0.011&0.036&0.047\\
&Ladder&-0.921&0.225&0.211&0.413&0.537\\\midrule
\multicolumn{2}{l}{Lower RMSE (of 9)}&9&4&4&0&1\\\bottomrule
\end{tabular}
\end{adjustbox}
\par\smallskip\footnotesize Portfolio-value bp. Named common-position columns hold positions fixed; Own allows each model to choose its positions. Negative favors R-AE. Counts use unrounded errors. 
\end{table}

Table~\ref{tab:common} shows that weighting improves all unhedged targets, but only four at Full and at AE positions and none at R-AE positions. At own positions only one cell improves. For the US bullet after refit, weighted RMSE falls from 5.455 to 4.358 bp without hedging, and from 4.875 to 4.670 bp at Full. At AE positions R-AE improves by 0.207 bp, but moving R-AE from those positions to its own raises its RMSE from 4.786 to 5.175 bp; the net own-position difference is +0.182 bp. Both realized volatility and ES for refitted R-AE exceed AE in eight of nine cells; no weighted--ordinary difference survives adjustment (Table~\ref{tab:refit}). The joint-fit comparison also has only one own-position improvement (Table~\ref{tab:cross}).

\subsection{Covariance Discrepancy, Curvature and Subsequent P\&L}\label{sec:movement-main}
For each training window use Full as reference and define $F=\norm{\Chat-C}_F$, $G=\norm{g}_2$, $D_h=\norm{\Delta h}_2$, and $D_h/G$ for $G>0$. Curvature-adjusted scores are $g^\top\AAc^{-1}g$ and $e^\top A_C^{-1}e$. The former is a squared metric bound, the latter a regret certificate. They differ from prediction of next-month losses. The global Frobenius discrepancy is in squared yield bp; projected discrepancies, curvature entries and objective values are in squared portfolio-value bp; curvature norms in portfolio-value bp and position distances in normalized position units.

\begin{table}[htbp]
\centering\singlespacing\caption{Decision discrepancies against Full and subsequent P\&L}
\label{tab:disc}
\small
\begin{adjustbox}{max width=\linewidth}
\begin{tabular}{lrrrrrrrr}
\toprule
&\multicolumn{4}{c}{Decision medians}&\multicolumn{4}{c}{Median rank correlations}\\
\cmidrule(lr){2-5}\cmidrule(lr){6-9}
Model&$F$&$G$&$D_h$&$D_h/G$&$F,D_h$&$G,D_h$&$D_h,M_d$&$D_h,\Delta M$\\\midrule
PCA&0.422&1.919&0.064&0.032&0.187&0.398&0.692&0.282\\
W-PCA&0.430&1.483&0.068&0.053&0.089&0.239&0.749&0.346\\
AE joint&1.227&3.571&0.108&0.031&0.031&0.112&0.635&0.396\\
R-AE joint&1.893&3.930&0.195&0.046&-0.013&-0.049&0.604&0.479\\
AE refit&0.485&1.727&0.057&0.033&0.225&0.335&0.558&0.188\\
R-AE refit&0.637&1.439&0.107&0.077&0.198&0.369&0.744&0.327\\\bottomrule
\end{tabular}
\end{adjustbox}
\par\smallskip\footnotesize 3,159 decisions per model. $M_d$ is next-month mean squared incremental P\&L, $\Delta M$ candidate minus Full mean squared P\&L. Correlations are medians of nine within-cell Spearman coefficients over 351 months. 
\end{table}

For refitted R-AE, median $G$ is smaller than AE's (1.439 vs. 1.727), yet median position distance is greater (0.107 vs. 0.057), with more than twice the median amplification (Table~\ref{tab:disc}). Across the four representations the curvature-adjusted metric has median within-cell rank correlations 0.59--0.71 with distance, versus 0.24--0.40 for $G$ and 0.09--0.22 for $F$ (Tables~\ref{tab:rev-score} and~\ref{tab:rev-rank}). Certificate--training-regret correlations largely reflect an identity because over 95\% of comparisons for each representation are interior.

Weighting lowers $G$ after refitting in 2,351 of the 3,159 decisions, but in 1,660 of those the position moves farther from Full; 1,556 of the 1,660 are interior for all three hedges. Conditional on smaller $G$, next-month mean squared P\&L is higher for R-AE in 1,183/1,660 (71.3\%) when distance increases and 225/691 (32.6\%) when distance decreases. The pooled difference is 38.7 percentage points (pointwise 95\% monthly block interval [30.8,46.2]); analogous joint-fit frequencies are 72.9\% and 22.2\%. Groups can differ in market conditions; the split was examined after observing fits. Distance relates more to incremental P\&L than to the increase in squared P\&L, as the covariance term in the variance identity can offset the incremental variance. Thus these conditional associations are not a trading prediction.

\subsection{Rolling Model Choice}\label{sec:selection-main}
\begin{table}[htbp]
\centering\singlespacing\caption{Risk and turnover from monthly selection}
\label{tab:select}
\small
\begin{adjustbox}{max width=\linewidth}
\begin{tabular}{lrrrrr}
\toprule
&\multicolumn{2}{c}{Volatility}&\multicolumn{2}{c}{97.5\% ES}&Annual\\
\cmidrule(lr){2-3}\cmidrule(lr){4-5}
Validation criterion&Median gap&Lower&Median gap&Lower&turnover\\\midrule
\multicolumn{6}{l}{A. Four representations vs. selector by curve RMSE}\\
Target RMSE&0.030&2&0.125&2&0.43\\
$F$&0.007&4&0.023&4&0.87\\
$G$&0.006&4&-0.019&6&1.19\\
Regret&-0.011&7&-0.042&6&0.62\\
Repriced variance&-0.013&7&-0.042&6&0.62\\
\midrule
\multicolumn{6}{l}{B. Six estimators vs. always using Full}\\
$F$&0.117&0&0.240&0&0.38\\
$G$&0.111&0&0.267&1&0.88\\
Regret&0.014&3&0.014&3&0.53\\
Repriced variance&0.013&3&0.014&3&0.55\\\bottomrule
\end{tabular}
\end{adjustbox}
\par\smallskip\footnotesize Median paired gap in portfolio-value bp, nine cells January 1995--March 2023, zero explicit cost. Lower counts negative gaps. Turnover is median annualized per 252 intervals; reference 0.34 (A) and 0.18 (B). 
\end{table}
Table~\ref{tab:select} isolates the importance of the available choice set. When a representation is required, regret improves on curve RMSE in seven cells for volatility and six for ES, but none survives multiplicity adjustment. Target RMSE raises both median risks; ranking by $G$ does not lower median volatility. With six candidates, regret chooses Full in 1,179 of 3,051 decisions and Shrink in 664. It reduces volatility versus Shrink in all nine cells but versus Full in only three; median gaps are $-0.033$ and $+0.014$ bp, respectively. The only Holm-significant reduction relative to Shrink is the Japanese barbell ($-0.210$ bp, adjusted $p=0.0378$). Repriced variance selects the same estimator as regret on 2,996 decisions, so a hindsight optimization solely for ranking may be unnecessary. The regret rule trades more; at 5 bp per unit of turnover it improves on Full in two rather than three cells. On the matched January 1996 start, using six, twelve and twenty-four validation months yields three, two and zero volatility improvements over Full at zero cost (Tables~\ref{tab:validation-cells} and~\ref{tab:lookback}).

We also examine adaptive direct ridge, projected principal component regression, and residual covariance shrinkage, all tuned using completed twelve-month validation intervals (Appendix~\ref{app:optional-estimators}). Adaptive AE residual estimation lowers gross volatility in seven cells and ES in five; median gaps versus Full are $-0.00146$ and $-0.00188$ bp. At 5 bp per turnover unit they are $-0.00155$ and $+0.00399$ bp, with six and four improvements; median turnover increases by 0.1365 per 252 intervals. Other adaptive estimators have positive median gross volatility gaps or differences zero to numerical precision. These small exploratory gaps are not evidence of robust superiority over Full.

\section{Controlled Experiments}\label{sec:simulation-main}
\subsection{Simulation Design and Population Diagnostics}\label{sec:oracle-main}
To vary dependence and tail behavior \citep{cont2001empirical}, the controlled experiments retain ten maturity nodes and the same three target portfolios and hedge design. For $q_j$ obtained by orthonormalizing the first six discrete Legendre-polynomial vectors, independent standard normal factors $f_j$ and independent Gaussian node noise $\eta$ with standard deviation 0.25 yield bp, the stable Gaussian shock is
\begin{equation*}
x=\sum_{j=1}^3\kappa_jq_jf_j+\eta,\qquad \kappa=(14,7,3.5).
\end{equation*}
A nonlinear law adds $\gamma[4q_4(f_1^2-1)/\sqrt2+3q_5 f_1f_2+2q_6(f_3^2-1)/\sqrt2]$, $\gamma\in\{0,0.5,1,1.5\}$. It adds directions but no independent latent factors. The stable heavy-tailed law multiplies Gaussian factors by a shared independent $\sqrt{3/\chi^2_5}$ (unit factor covariance). The rotating Gaussian law replaces $q_j$ with $\cos(\vartheta)q_j+\sin(\vartheta)q_{j+3}$ for $j=1,2,3$, initial training $\vartheta=0$ and six blocks of 63 test observations at $\vartheta_b=(b-1)\pi/15$. Because Student-$t$ shocks have finite second moments but no nonzero exponential moments, all simulation comparisons use common linearized P\&L. Each static path has 756 training and 1,500 test shocks; rolling designs use 756 trailing shocks and 378 test shocks, refitting every 63. There are 200 common-draw paths per scenario, NumPy SeedSequence $(512024,p)$ for $p=0,\ldots,199$. Pointwise paired Student-$t$ intervals across paths describe simulation precision and are not Holm-adjusted.

In the nonlinear static law at $\gamma=1$, ordinary joint AE reduces bullet ES by 28.185 bp relative to PCA (95\% interval $[-29.294,-27.077]$), but increases it by 0.092 bp relative to Full ($[0.072,0.112]$). Under rotating loadings AE has a higher ordinary curve RMSE (2.266 versus 2.221 bp), but lower mean volatility and ES than PCA for all three portfolios; on the ladder its ES difference is $-5.066$ bp relative to PCA ($[-6.255,-3.877]$) and $+9.631$ bp relative to Full ($[8.595,10.667]$). Thus the reconstruction ranking and hedge ranking can diverge in either direction.

\begin{figure}[!htbp]
\centering\includegraphics[width=0.88\textwidth]{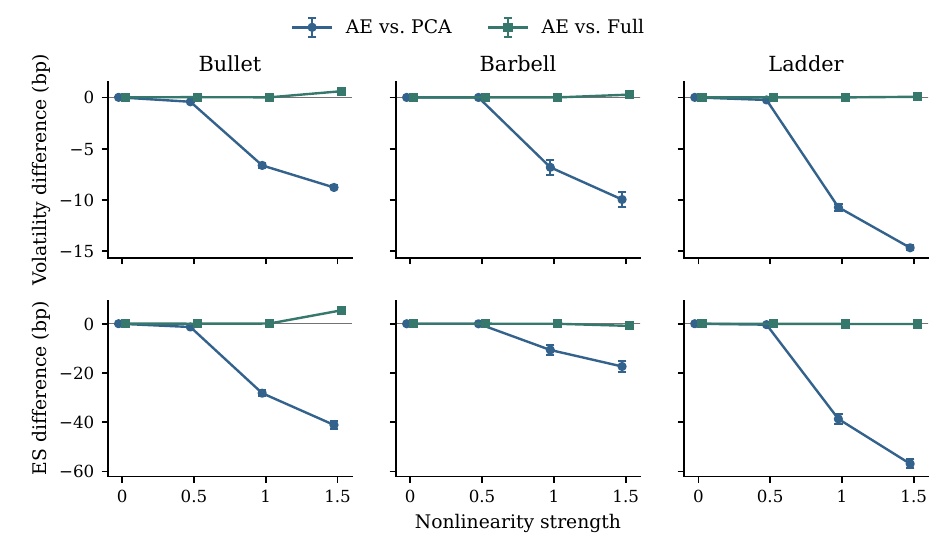}
\caption{Risk differences by nonlinearity strength. Ordinary joint-fit AE minus PCA or Full, in portfolio-value bp. Error bars are paired pointwise 95\% intervals across 200 paths; panels share vertical limits within each outcome.}
\label{fig:nonlin}
\end{figure}
Figure~\ref{fig:nonlin} shows that increasing nonlinearity changes the relative performance against PCA much more than against Full.

For population validation define $C^*$ as the analytic covariance in each of the stable Gaussian and $\gamma=1$ nonlinear designs; let $h^*$ be its constrained optimum under the path's training penalty. Compute $R=J_{C^*}(h_{\Chat})-J_{C^*}(h^*)$. In the nonlinear bullet, mean regret is 294.510 for PCA, 3.048 for joint AE, 2.894 after refitting, and 2.782 for Full (squared portfolio-value bp). For the nonlinear PCA barbell, the correlation of $G$ with population regret is $-0.198$ but that of distance with regret is 0.999. These results highlight the importance of curvature and boundary conditions.

\begin{table}[htbp]
\centering\singlespacing\caption{Population regret versus scores relative to oracle or Full}
\label{tab:oracle}
\small
\begin{adjustbox}{max width=\linewidth}
\begin{tabular}{llrrrrr}
\toprule
Law&Reference&$F$&$G$&$D_h$&Metric&Certificate\\\midrule
Gaussian&Oracle&0.057&0.460&0.795&0.997&1.000\\
Nonlinear&Oracle&0.257&0.524&0.769&0.995&1.000\\
Gaussian&Full&0.025&0.095&0.227&0.222&0.220\\
Nonlinear&Full&0.147&0.012&0.336&0.092&0.148\\\bottomrule
\end{tabular}
\end{adjustbox}
\par\smallskip\footnotesize Median Spearman correlation over 21 model--portfolio groups, each 200 paired paths. Base ridge multiplier $10^{-4}$, limits $\pm2$. Metric and certificate are $g^\top\AAc^{-1}g$ and $e^\top A_C^{-1}e$ for the indicated reference. Outcome always population penalized regret. Oracle inputs are not observable at trade time. 
\end{table}
In Table~\ref{tab:oracle}, the oracle certificate is exact at interior pairs, while metrics and certificates computed from Full are weakly correlated with the same population regret (0.092--0.222). Under tighter limits $\pm0.5$ the median oracle certificate tightness falls to 0.633 (Gaussian) and 0.691 (nonlinear); common-face reduced metric correlations remain 0.999 and 0.997. The oracle explains regret but is not available at trade time. Appendix~\ref{app:oracle-score-sensitivity} details both reference choices and sensitivity to ridge penalties and bounds.

\subsection{When Does Dimension Reduction Pay?}\label{sec:frontier-main}
A direct hedge with $m=3$ instruments and 756 observations estimates only three slopes. To isolate the role of instrumental dimension, consider centered instrument returns $X$ and target $Y=X^\top\beta+\eta$, with independent Gaussian principal coordinates of variances $\lambda_j>0$ and independent Gaussian error variance $\sigma^2>0$. In a fixed population basis, dropping coordinates $k+1,\ldots,m$ omits hedgeable variance $B_k=\sum_{j>k}\lambda_j\beta_j^2$. For no bounds and zero penalty, using $n>m+2$ independent training observations and sample centering, expected out-of-sample residual variance from $k$ fitted slopes is
\begin{equation*}
(\sigma^2+B_k)\frac{n-2}{n-k-2}.
\end{equation*}
Comparing this expected variance with that obtained using all $m$ slopes, compression lowers expected hedge variance precisely when
\begin{equation}
\label{eq:pcr}
 \frac{B_k}{\sigma^2}<\frac{m-k}{n-m-2}.
\end{equation}
\begin{proof}[Derivation of the fixed-basis variance and threshold]
Let $Z$ contain the first $k$ instrument coordinates after subtracting their sample means and write $\Lambda_k=\operatorname{diag}(\lambda_1,\ldots,\lambda_k)$. The omitted coordinates and noise contribute independent residual variance $v_k=\sigma^2+B_k$. Conditional on $Z$, the slope error has mean zero and covariance $v_k(Z^\top Z)^{-1}$. Its contribution to new hedge variance is $v_k\operatorname{tr}[\Lambda_k(Z^\top Z)^{-1}]$ in conditional expectation. After whitening, each diagonal entry of the inverse cross-product is the reciprocal residual sum of squares from regressing one standardized coordinate on the other $k-1$ and an intercept. That sum has a $\chi^2_{n-k}$ law, with reciprocal mean $1/(n-k-2)$. Adding the irreducible $v_k$ gives $v_k(1+k/(n-k-2))$. No estimated intercept enters the variance of the new hedge. Comparing this expression at $k$ and $m$ gives \eqref{eq:pcr}.
\end{proof}

This is the Gaussian regression trade-off of \citet{breiman1983variables}, here expressed for hedge variance. With $m=8,k=3$, the tolerable loss of hedgeable variance falls from 2.07\% of residual variance at $n=252$ to 0.67\% at $n=756$; at historical $m=3$, reducing to two would require less than $1/751$ (about 0.13\%). This is a fixed-basis identity, not a universal criterion for learned curve features.

In the instrument simulation, the leading eigenvalues equal one, the remaining eigenvalues 0.01, $B_3=0.01$ and $\sigma^2=1$. We project onto the three leading sample directions while leaving the target unchanged, then optimize the original instrument-coordinate box problem. The benchmark Full uses the same samples and common penalty without projection. Both positions are evaluated under unpenalized population variance. Table~\ref{tab:instr} compares the resulting population variances.
\begin{table}[htbp]
\centering\singlespacing\caption{Change in population variance from three instrument directions}
\label{tab:instr}
\small
\begin{adjustbox}{max width=\linewidth}
\begin{tabular}{rr r rrr}
\toprule
&&Known basis&\multicolumn{3}{c}{Estimated basis, ridge and limits}\\
\cmidrule(lr){4-6}
$m$&$n$&Unrestricted&Base&Larger ridge&Tighter limits\\\midrule
4&64&-0.0076&-0.0056&0.0034&0.0026\\
4&252&0.0060&0.0061&0.0065&0.0032\\
4&756&0.0087&0.0087&0.0072&0.0030\\
8&64&-0.0868&-0.0664&-0.0126&-0.0047\\
8&252&-0.0108&-0.0098&0.0028&-0.0025\\
8&756&0.0033&0.0034&0.0059&0.0008\\\bottomrule
\end{tabular}
\end{adjustbox}
\par\smallskip\footnotesize Reduced minus Full in units of residual variance. Known basis analytic; other columns mean over 4,000 paired samples. Base $P=10^{-4}I$, box $\pm2$; change only ridge to $0.01I$ or limits to $\pm0.5$. Monte Carlo standard errors and the extended grid are in Table~\ref{tab:frontier} and Appendix~\ref{app:instrument-grid}.
\end{table}
For $m=8,n=252$, base projected variance decreases by 0.0098 (Monte Carlo standard error 0.00020); larger ridge reverses the sign and tighter limits attenuate the gain. At 756 observations Full has lower mean variance in each displayed regularization setting. The wider experiment spans 4--32 instruments, 64--756 training observations, omitted variance, weak eigenvalues, limits, ridge, serial dependence and loading rotation. With 16 or 32 instruments, base compression improves mean variance at all tested lengths, including 756 (differences $-0.00737$ and $-0.02942$). With eight instruments at 756 observations the independent case difference is $+0.00341$, versus $-0.00391$ for AR(1) coefficient 0.6 and $-0.00155$ after a 30-degree halfway rotation. A ridge of 0.1 reverses the advantage at all five lengths in the eight-instrument design. These experiments identify conditions under which discarding weak directions may improve population variance, not realized gains in historical bond trading.

\section{Robustness, Limitations and Conclusion}\label{sec:discussion}
\subsection{Supporting Sensitivity Analyses}
The supplement reports paired results for alternative network specifications, training windows and bottlenecks, rank and linear controls, position bounds, penalties, transaction costs, shorter and longer maturity grids, common calendar, and strict maturity support. Full's median advantage persists: across 99 refitted model--specification--market--portfolio comparisons to matched Full, volatility is strictly lower in 10 and ES in 18, with median differences $+0.062$ and $+0.176$ bp. Repeating the US fits with one and two BLAS threads shows refitting mitigates but does not eliminate numerical position variation. The initialization experiments use five predetermined seeds on nine historical windows and the first 20 paths in each of two static simulation designs. In the simulations the median diameter-to-distance ratio falls from 1.29 to 0.30 for ordinary Gaussian AE, from 2.12 to 0.55 for ordinary nonlinear AE and from 2.71 to 2.04 for nonlinear R-AE. Learned hidden features remain sensitive to initialization even after output refitting. All 400 fits satisfy the stopping criterion and are retained in the analysis. The sensitivity samples are descriptive.

Across the alternate bounds and ridges, both refitted networks retain positive median risk gaps versus Full. They also turn over more, with diagonal correction reducing turnover. On the shared calendar Full has lowest volatility in eight cells and lowest ES in seven; for intervals opening in 2010 or later the respective counts are five and seven. The matched-grid sensitivity through 25 years retains seven of nine cells with lowest volatility and through 30 years five of six. The tail-reranking and maturity-support diagnostics (Section~\ref{sec:ladder}, Appendices~\ref{app:data} and~\ref{app:japan}) and alternative instrument sets (Section~\ref{sec:hedge_sets}) clarify the channels underlying these sensitivities. These analyses illuminate robustness and limitations; they are not independent confirmation of the primary selection comparison.

\subsection{Conclusion and Decision Implications}
A curve representation changes the constrained hedge through its effect on instrument covariances with the portfolio remaining after a reference hedge. Orthogonal training residuals identify exactly the residual covariance channel; curvature and binding constraints determine the position response and regret. Our mathematical results are exact conditional statements, while the numerical comparisons are contingent on their chosen data and designs. Weighting unhedged exposures improves reconstruction for all nine targets, but not generally at common hedged exposures or model-specific positions. A model can have smaller reconstruction error and even smaller projected covariance discrepancy, yet produce a larger trade.

Past hedge regret is a more directly relevant selection score than reconstruction when the choice is confined to representations. But the observed improvement is small, does not survive adjustment, and largely disappears when a direct estimator is available. Full needs only three slopes in the main application, generally lowers risk and turns over less than switching across estimators. In controlled experiments the value of dimension reduction grows with the number of instruments, reduced effective sample size, and small omitted hedgeable variance; existing ridge or constraints can reduce its incremental value. Oracle certificates explain reference-relative loss, not true future regret when the reference is itself estimated.

The historical exercise is retrospective, conditions inference on fitted strategy paths, lacks a verified untouched sample and uses fixed-maturity shock repricing rather than tradeable total returns. Results do not warrant an unconditional recommendation to switch among representations. A frozen prospective protocol, real-time curve and price availability, carry, roll-down, funding, and realistic trading costs are needed for a confirmatory strategy evaluation. Further work can study decisions in larger instrument spaces under time-varying covariance and joint estimation and optimization, with selection and evaluation separated ex ante.

\section*{CRediT Authorship Contribution Statement}
\textbf{Yifan He:} Conceptualization, Methodology, Software, Formal analysis, Investigation, Data curation, Visualization, Writing -- original draft. \textbf{Svetlozar T. Rachev:} Conceptualization, Methodology, Supervision, Writing -- review and editing.

\section*{Declaration of Competing Interests}
The authors declare that they have no known competing financial interests or personal relationships that could have appeared to influence the work reported in this paper.

\section*{Funding}
This research did not receive any specific grant from funding agencies in the public, commercial, or not-for-profit sectors.

\section*{Data Availability}

The replication package is publicly available on Zenodo (version~2) at \url{https://doi.org/10.5281/zenodo.25585940}. It contains audited yield-curve inputs, analysis code, numerical results, Lean~4 verification sources and records, and checksums. The original source data, downloaded on 23 November 2026, are not redistributed; the archive documents their provenance and processing.

\section*{Supplementary Material}
The accompanying Online Supplement contains extended results, sensitivity analyses and computational specifications, including the supplementary tail-risk derivation. References to Sections S1--S4 and Appendices A--G, including their numbered tables and figures, refer to this separate document.

\section*{Declaration of Generative AI and AI-Assisted Technologies\\ in the Manuscript Preparation Process}
During the preparation of this work, the authors used Claude (Anthropic) and ChatGPT (OpenAI) to assist with manuscript preparation and the research activities described in Section~\ref{sec:computational-verification}, including mathematical derivation, proof formalization, code development, and computational verification. ChatGPT also assisted in organizing and shortening the manuscript. The authors retain full responsibility for the content and for reviewing and editing all AI-assisted material.

\printbibliography[title={References}]
\end{document}